\documentclass[lettersize,journal]{IEEEtran}
\usepackage{amsmath,amsfonts}
\usepackage[ruled]{algorithm2e}
\usepackage{array}
\usepackage[caption=false,font=normalsize,labelfont=sf,textfont=sf]{subfig}
\usepackage{textcomp}
\usepackage{stfloats}
\usepackage{url}
\usepackage{amssymb}
\usepackage{verbatim}
\usepackage{soul}
\usepackage{graphicx}
\usepackage{cuted}
\usepackage{bm} 
\usepackage{multirow}
\usepackage{color}
\usepackage{xcolor}

\usepackage{cite}
\begin{document}
\title{Endogenous Agile AFDM for Security in 6G and Beyond: Principles, Applications and Key Technologies}

\author{Caiqin Li, Haibo Chen, Xingyao Zhang, Haoran Yin, \textit{Member, IEEE}, Yanqun Tang, \textit{Member, IEEE}, Chunjiang Ma, Di Zhang, \textit{Senior Member, IEEE}, Yao Ge, \textit{Senior Member, IEEE}, Yuanhan Ni, \textit{Member, IEEE}, and Kaizhi Huang  
\thanks{
        The work of Caiqin Li, Haibo Chen, Xingyao Zhang, and Yanqun Tang was supported in part by the National Science and Technology Major Project of Cyberspace Security under Grant No. 2026ZD1502404, in part by the Key Program of the NSAF Joint Fund of the National Natural Science Foundation of China under Grant U2630212, in part by the National Key Laboratory of Electromagnetic Energy under Project No. 614221725020303, and in part by the Shenzhen Science and Technology Major Project under Grant KJZD20240903102000001.
        
        Caiqin Li, Haibo Chen, Xingyao Zhang, and Yanqun Tang (corresponding author) are with the School of Electronics and Communication Engineering, Sun Yat-sen University, Shenzhen 518107, China, and also with the Guangdong Provincial Key Laboratory of Sea-Air-Space Communication, China (e-mail: licq6@mail2.sysu.edu.cn; chenhb79@mail2.sysu.edu.cn; zhangxy956@mail2.sysu.edu.cn; tangyq8@mail.sysu.edu.cn);

        Haoran Yin is with the School of Computing and Information Technology, Great Bay University, Dongguan 523000, China (e-mail: yinhr@gbu.edu.cn);

        Chunjiang Ma (corresponding author) is with the School of Electronic Science,  National University of Defense Technology, Changsha 410073, China (e-mail: machunjiang13@nudt.edu.cn);

        Di Zhang is with the School of Intelligent Systems Engineering, Sun Yat-sen University, Shenzhen 518107, China (e-mail: dr.di.zhang@ieee.org);

        Yao Ge is with the AUMOVIO-NTU Corporate Laboratory, Nanyang Technological University, Singapore 639798 (e-mail: yao.ge@ntu.edu.sg);

        Yuanhan Ni is with the School of Electronic and Information Engineering, Beihang University, Beijing, China (e-mail: yuanhanni@buaa.edu.cn);
        
        Kaizhi Huang is with the National Digital Switching System Engineering and Technological Research Center, Zhengzhou 450002, China (e-mail: huangkaizhi@tsinghua.org.cn).
	}  
}
\markboth{}%
{Shell \MakeLowercase{\textit{et al.}}: A Sample Article Using IEEEtran.cls for IEEE Journals}
\maketitle

\begin{abstract}
\textbf{Future 6G space-air-ground-sea integrated network (SAGSIN) is expected to support increasingly diverse integrated sensing and communication (ISAC) requirements in highly dynamic and heterogeneous environments. Meanwhile, emerging hybrid threats such as interception, eavesdropping, jamming, and spoofing (IEJS) pose unprecedented security challenges to these complex systems.
Conventional waveforms struggle to balance stringent performance and security demands, often requiring complicated multi-strategy integration.
To tackle these issues, this paper proposes an agile mechanism based on affine frequency division multiplexing (AFDM).
Benefiting from its flexible chirp-based subcarrier structure, AFDM enables reliable communication and high-precision sensing, while inherently supporting endogenous multidimensional agility in waveform, parameter, and intelligence dimensions.
We establish hybrid IEJS threat models, elaborate the principles of the agile AFDM-based scheme, and design customized signal processing strategies for real-time adaptation in various 6G scenarios.
Consequently, this work establishes a waveform-level endogenous security paradigm, providing a robust and adaptive foundation for future heterogeneous 6G networks.
}
\end{abstract}

\section{Introduction}
\begin{figure}[htbp]
    \centering
    \includegraphics[width=1\linewidth]{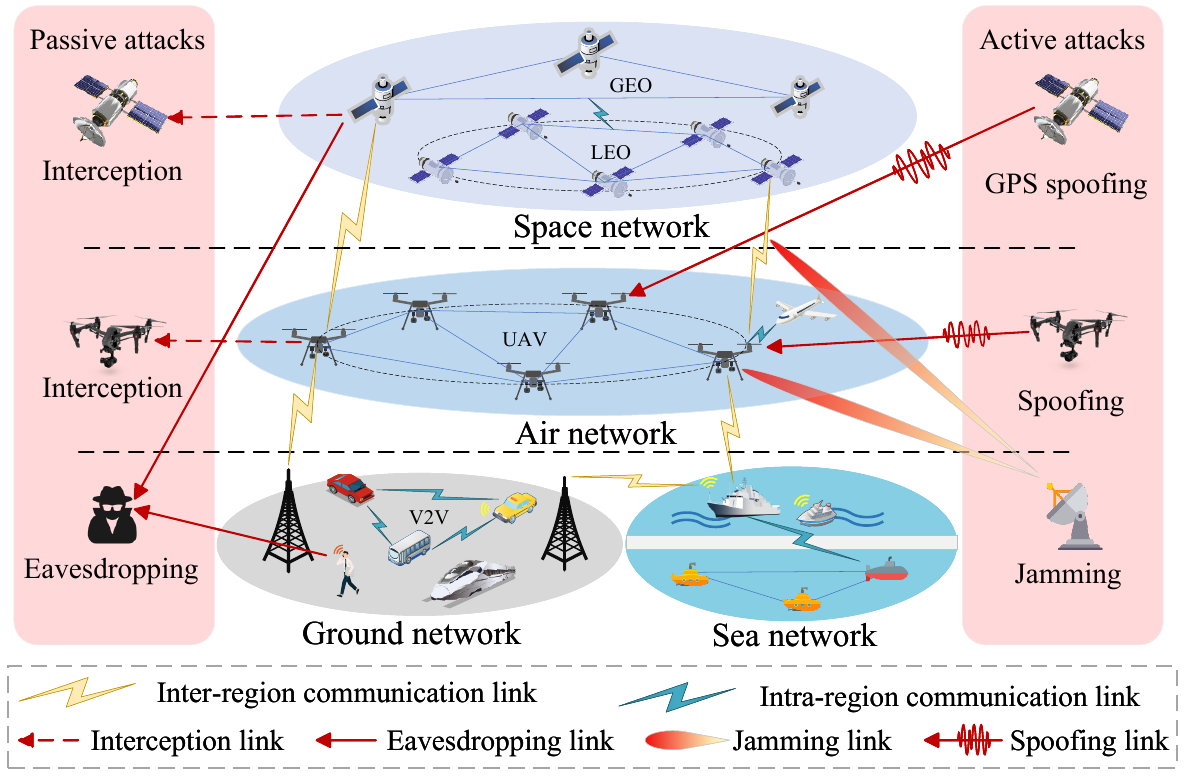}
    \caption{The 6G SAGSIN architecture and its security vulnerabilities.}
    \label{fig:scenarios}
\end{figure}

The vision of sixth-generation (6G) wireless network is to achieve truly global, seamless and robust connectivity. This calls for a transition from conventional terrestrial network to the space-air-ground-sea integrated network (SAGSIN) \cite{bb 6G}.
SAGSIN functions as a deeply heterogeneous architecture that integrates satellite communication networks, aerial networks, terrestrial networks, and marine communication networks. As illustrated in Fig. \ref{fig:scenarios}, this integrated framework ensures seamless service availability across the globe but faces severe transmission challenges at the physical layer.

\textbf{Diverse transmission requirements:} The high mobility scenarios within this integrated network suffer severe Doppler shifts. These shifts destroy subcarrier orthogonality in conventional orthogonal frequency division multiplexing (OFDM) waveforms, resulting in significant inter-carrier interference (ICI) and performance degradation. 
Meanwhile, the intrinsic heterogeneity of SAGSIN introduces diverse propagation characteristics and service requirements across different network regions. Such diversity makes it difficult for a single fixed waveform configuration to satisfy the requirements of all scenarios.

\textbf{Security threats:} The open links and dynamic topologies render the network vulnerable to diverse security threats. For instance, the broadcast nature of satellite-to-ground links is inherently susceptible to signal interception and eavesdropping. The dense node deployment and dynamic topologies of unmanned aerial vehicle (UAV) networks complicate node authentication, exposing the system to severe spoofing attacks from malicious nodes. Furthermore, the intrinsic heterogeneity and inter-region connectivity of SAGSIN enlarge the attack surface, allowing malicious attacks occurring in one region spread to entire networks. Such systemic propagation leads to hybrid attacks including interception, eavesdropping, jamming, and spoofing (IEJS).

To address these challenges, this article investigates an agile waveform mechanism based on affine frequency division multiplexing (AFDM) that enables both communication robustness and security enhancement. 
Leveraging its unique chirp-based subcarrier structure, AFDM exhibits inherent resilience against severe Doppler frequency shifts, improving communication reliability in high-mobility scenarios \cite{bb AFDM bemani}, \cite{bb AFDM yin}. 
Besides, AFDM possesses an endogenous agility capability due to its tunable chirp parameters $c_1$ and $c_2$.
Dynamic configuration of these parameters provides waveform flexibility across heterogeneous scenarios and introduces uncertainty to unauthorized receivers, thereby offering potential benefits for both communication robustness and security enhancement \cite{bb AFDM_secure luo}.
\begin{figure*}[t]
    \centering
    \includegraphics[width=1\linewidth]{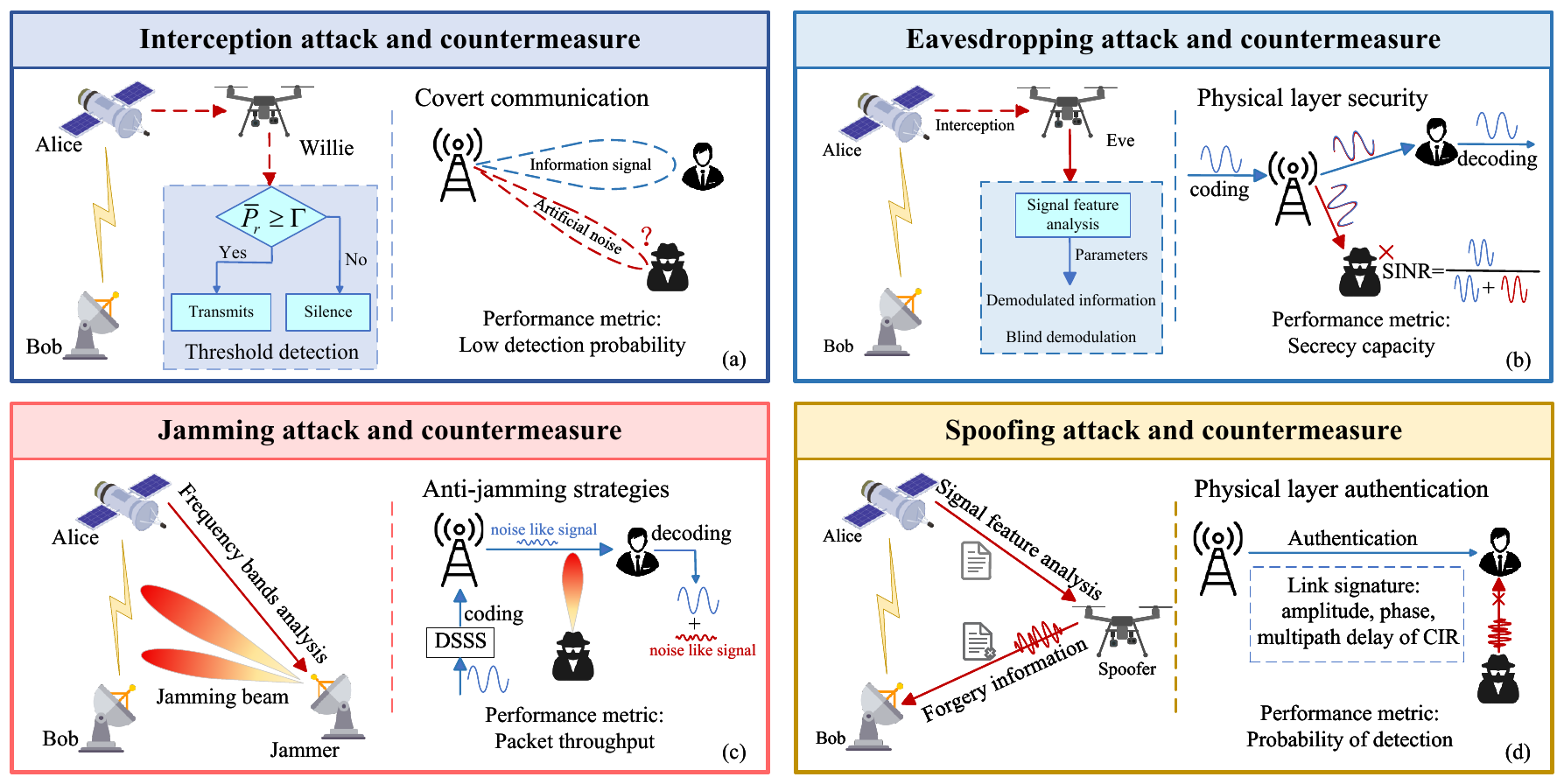}
    \caption{Hybrid security threats model and conventional countermeasures: a) Interception attack and covert communication; b) Eavesdropping attack and PLS;
    c) Jamming attack and anti-jamming strategies; d) Spoofing attack and physical layer authentication.}
    \label{fig:threats}
\end{figure*}

Leveraging the inherent configurable parameters of AFDM, we construct a flexible waveform agility mechanism from three perspectives.
Specifically, \textbf{coarse-grained waveform agility} reshapes the time-frequency structure of the signal through macro-adjustments of the two chirp parameters. This process facilitates fluent waveform switching among OFDM, orthogonal chirp division multiplexing (OCDM), and AFDM, thereby improving adaptability and reliability in heterogeneous networks.
\textbf{Fine-grained parameter agility} incorporates the randomization of chirp parameters and mixed numerology, such as transmission bandwidth, subcarrier spacing, or cyclic prefix (CP) lengths. This process injects dynamic uncertainty into the waveform characteristics, significantly enhancing resilience against potential security threats. 
\textbf{Full-grained intelligent agility} integrates these approaches with artificial intelligence (AI), establishing an adaptive security barrier in physical layer for 6G networks.

This article is organized as follows, we first analyze the IEJS threat model, highlighting the necessary transition from conventional fixed waveform designs toward a more flexible and adaptive waveform agility paradigm. 
We then present the fundamentals of AFDM against IEJS from three perspectives, i.e., coarse-grained waveform agility, fine-grained parameter agility and full-grained intelligent agility, which together form a multidimensional agility mechanism capable of effectively countering sophisticated security threats. 
Furthermore, we explore advanced signal processing strategies based on this mechanism to demonstrate the practical value. Finally, we discuss prospective application scenarios and potential future research directions for secure waveform design in next-generation wireless networks.

\section{Interception, Eavesdropping, Jamming, and Spoofing Attacks}
Integrated networks suffer hybrid security threats, including interception, eavesdropping, jamming and spoofing. 

\textbf{Interception Attack:} Interception attack aims to detect the presence of transmission activities between legitimate communication parties. Within the typical Alice-Bob-Willie model illustrated in Fig. \ref{fig:threats}(a), the adversary Willie performs threshold detection based on the average received signal power to infer Alice’s transmission state. 
If the observed power exceeds the threshold, Alice is judged to transmit; otherwise, Alice remains silent.
Existing covert communication techniques reduce the detectability of legitimate transmissions by introducing uncertainty through artificial noise (AN), power control, or trajectory optimization \cite{bb interception}.
The effectiveness of these techniques is evaluated using the expected low detection probability.

\textbf{Eavesdropping Attack:} Eavesdropping attack can be viewed as an extension of interception, aiming to detect and recover information from signals.
Within the three-node model illustrated in Fig. \ref{fig:threats}(b), the adversary Eve first analyzes waveform types and estimates necessary transmission parameters.
For AFDM waveform, Eve must additionally estimate the unique chirp parameters ($c_1, c_2$), which introduce an extra dimension of complexity to the signal recovery process. 
Once these parameters are successfully derived, Eve employs them to demodulate the intercepted signal and recover the confidential information. 
Physical layer security (PLS) techniques exploit the characteristics of the wireless channel to successfully perform data decoding while preventing eavesdroppers from doing so \cite{bb pls}.
The theoretical performance limit is characterized by the secrecy capacity, defined as the difference between the legitimate and eavesdropping channel capacities.

\textbf{Jamming Attack:} Unlike passive interception and eavesdropping, jamming is an active attack that disrupts legitimate communication links by injecting high-power malicious signals, thereby degrading communication reliability. 
As illustrated in Fig. \ref{fig:threats}(c), the jammer can launch various attacks such as tone jamming (TJ), narrowband jamming (NBJ), broadband jamming (BBJ), and sweeping jamming (SWJ),  to disrupt signal reception at Bob.
Traditional anti-jamming techniques, such as frequency hopping spread spectrum (FHSS) and direct sequence spread spectrum (DSSS), mitigate interference by avoiding or suppressing jamming signals \cite{bb jamming}. 
The effectiveness of anti-jamming strategies is typically evaluated using BER and packet throughput.

\textbf{Spoofing Attack:} Spoofing attack aims to deceive legitimate receivers by transmitting forged signals with characteristics similar to legitimate transmissions. 
As illustrated in Fig. \ref{fig:threats}(d), the spoofer first eavesdrops legitimate signal and then launches replay or signal forgery attacks to mislead Bob. 
In replay attack, spoofer sends a signal identical to the intercepted legitimate signal; in information forgery attack, spoofer sends a forged signal with a structure similar to the legitimate signal.
To detect such attack, physical layer authentication utilizes unique link signatures extracted from the channel impulse response (CIR) to effectively identify spoofers. 
The efficacy of these authentication strategies is quantified by the probability of detection.

Conventional security strategies, such as PLS, covert communications, etc., are typically designed to defend against individual attack types, making them insufficient to cope with hybrid IEJS threats in future 6G integrated networks.
Therefore, future 6G networks require agile waveform designs that can dynamically adapt waveform characteristics to diverse attack conditions.

\section{Fundamentals of AFDM against IEJS}
In this section, we elaborate the principles of AFDM and its endogenous agility mechanism, including coarse-grained waveform agility and fine-grained parameter agility.
We further discuss full-grained intelligent agility as an envisioned extension for future 6G systems to coordinate waveform agility and parameter agility.

\begin{figure*}[htbp]
    \centering
    \includegraphics[width=1\linewidth]{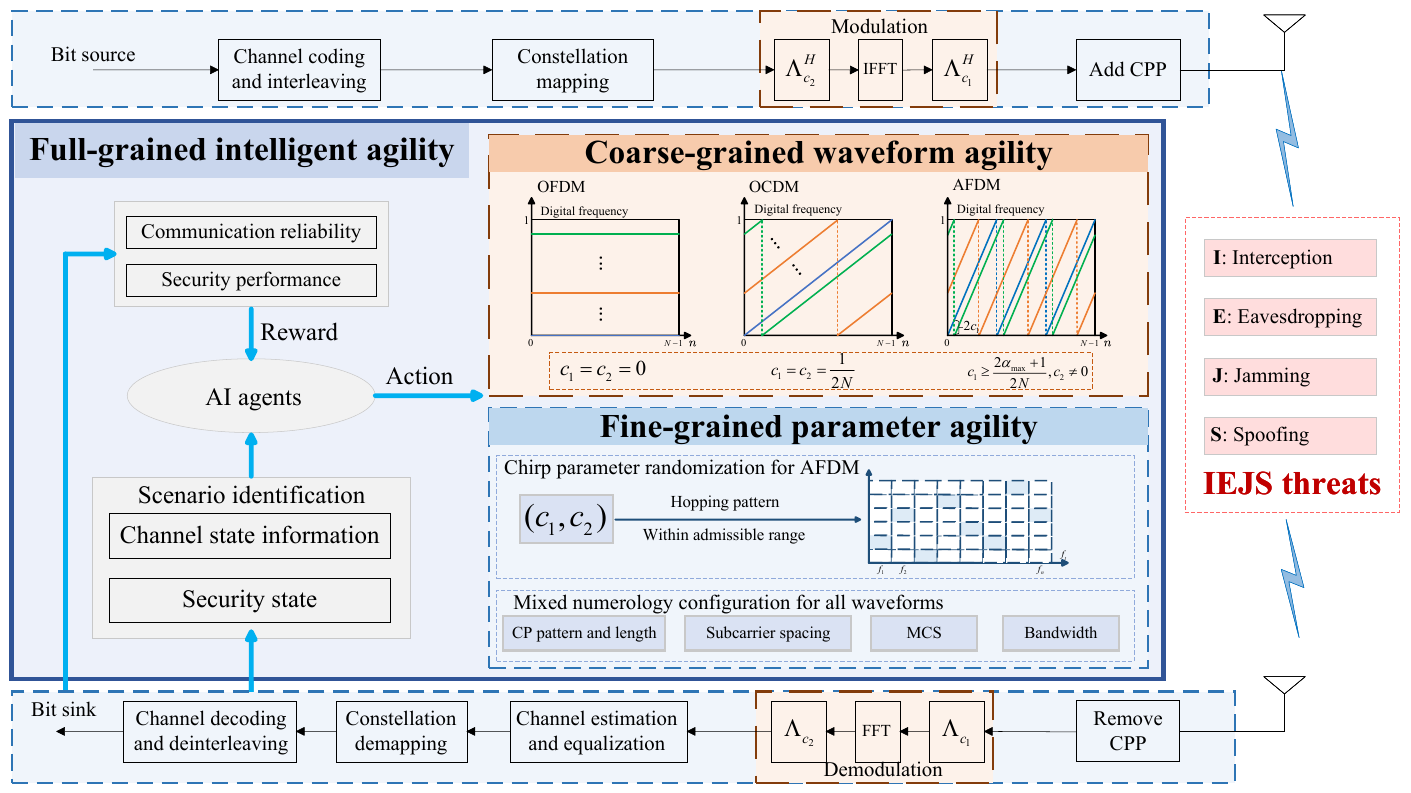}
    \caption{Multidimensional agility mechanism based on AFDM across waveform, parameter and intelligent dimensions.}
    \label{fig:fundamental}
\end{figure*}

\subsection{Coarse-Grained Waveform Agility}
AFDM is a novel chirp-based multicarrier modulation scheme for high mobility communications in next-generation systems. Unlike conventional OFDM, which employs fixed sinusoidal subcarriers, AFDM utilizes the inverse discrete affine Fourier transform (IDAFT) to map $N$ information symbols onto $N$ orthogonal chirp subcarriers. As illustrated in Fig. \ref{fig:fundamental}, these chirp subcarriers exhibit a time-frequency spanning nature, such that each DAFT-domain symbol interacts with multiple propagation paths characterized by different delays and Doppler shifts. Through appropriate chirp parameter design, these delay-Doppler components are mapped into separable positions in the DAFT domain, which mitigates path aliasing and enables each symbol to exploit the diversity provided by multiple resolvable paths. Consequently, AFDM can achieve full path diversity and maintain robust transmission in high-mobility doubly dispersive channels\cite{bb AFDM yin}.
Furthermore, AFDM introduces two tunable parameters, $c_1$ and $c_2$. Specifically, $c_1$ is associated with the quadratic term of the discrete time index $n$, generating a uniform linear chirp rate of $2c_1$ across all subcarriers. $c_2$ corresponds to the quadratic term of subcarrier index $m$, introducing distinct initial phases.

Based on the decisive role of the parameters $c_1$ and $c_2$ in shaping the time-frequency signal structure, this paper proposes a coarse-grained waveform agility strategy. 
By coarsely tuning these parameters, the system can reconfigure the chirp slope and initial phase of subcarriers, enabling seamless transitions among three representative waveforms, i.e., OFDM, OCDM, and AFDM \cite{bb unified waveform}, as illustrated in Fig. \ref{fig:fundamental}. 
Accordingly, the most suitable waveform configuration can be dynamically selected according to channel characteristics and communication requirements, thereby enhancing communication robustness in heterogeneous 6G networks.

The adaptive transition process among waveform schemes is decided by the underlying channel characteristics. In terrestrial scenarios with static or low mobility channel condition, the system configures the parameters as $c_1 = c_2 = 0$. In this case, the chirp rate $2c_1$ of the subcarriers in time-frequency domain turns to zero, causing the waveform revert to the classical OFDM. 
This configuration leverages the low computational complexity of OFDM and its mature multipath interference mitigation capability to enhance spectral efficiency in time-invariant channels.
For specialized environments such as underwater acoustic (UWA) communications, which are characterized by severe multipath propagation and intense Doppler spreading, the system seamlessly transitions to OCDM by setting $c_1 = c_2 = 1/2N$. 
OCDM exploits the high-resolution autocorrelation characteristics of chirp signals and their intrinsic robustness to Doppler shifts to effectively suppress the adverse effects of narrow bandwidth and Doppler expansion in underwater channels.
Furthermore, in extreme high-mobility scenarios such as satellite-to-ground links, the system invokes the AFDM by further optimizing the value of $c_1$. This process effectively isolates severe Doppler shifts from multipath delays, allowing the receiver to capture full path diversity.

This coarse-grained waveform agility mechanism improves communication robustness by dynamically selecting the most suitable waveform according to channel characteristics and service requirements.

\subsection{Fine-Grained Parameter Agility}
\label{sec3.2}
To address hybrid IEJS threats in 6G integrated networks, we further propose a fine-grained parameter agility mechanism built upon the coarse-grained waveform switching mechanism. This mechanism consists of two core components, AFDM-specific chirp parameter randomization and generalized mixed numerology configuration, as illustrated in Fig. \ref{fig:fundamental}. 
The former exploits the unique configurability of AFDM to introduce waveform-level endogenous security enhancement, while the latter extends the agility capability to other waveform candidates by dynamically adjusting common physical layer parameters.

For AFDM systems, beyond enabling waveform switching through fixed parameter sets, the chirp parameters $c_1$ and $c_2$ can be further randomized at a fine-grained level. 
This agility is performed within a communication-feasible parameter region so that the security-oriented variation does not compromise the reliability of the legitimate link. Specifically, $c_2$ mainly controls the initial phase of the chirp subcarriers and has a period of $1$. Given its negligible impact on demodulation performance, $c_2$ offers superior configuration flexibility and is often set as an arbitrary irrational number. 
In contrast, $c_1$ determines the chirp rate and directly affects the full diversity gains of systems. 
Its selection must carefully balance two fundamental constraints to maintain communication reliability. 
First, as demonstrated in \cite{bb AFDM_parameter analyze}, a lower bound $c_1 \geq (2\alpha_{\max} + 1) / 2N$ is required to effectively decouple the delay and Doppler components in high-mobility channels.
Here, $\alpha_{\max}$ denotes the maximum integer Doppler index of the channel, normalized by the subcarrier spacing.
An insufficient $c_1$ lower than this bound leads to path aliasing and severe performance degradation. 
Meanwhile, the upper bound of $c_1$ is constrained by the system’s guard interval.
If $c_1$ is set excessively high, the channel estimation region may extend beyond the predefined guard region in the DAFT domain. Consequently, surrounding data symbols may be misidentified as channel paths, leading to inaccurate channel estimation and degraded demodulation performance.

In the proposed fine-grained agility mechanism, the chirp parameters $c_1$ and $c_2$ are jointly selected within their corresponding feasible regions for each frame or symbol. If the chirp parameters estimated by an eavesdropper deviate from the actual values beyond the mismatch interval $\Delta c$, the resulting transform mismatch causes severe demodulation degradation. Therefore, an eavesdropper relying on brute-force demodulation must search $c_1$ and $c_2$ with a resolution sufficiently finer than their corresponding mismatch intervals. As demonstrated in \cite{bb AFDM_inherent secure}, the mismatch intervals decrease approximately with the square of the number of subcarriers $N$, resulting in approximately $O(N^2)$ candidate values for each chirp parameter and a joint brute-force parameter-search complexity of $O(N^4)$. Consequently, the joint hopping of $c_1$ and $c_2$ substantially enlarges the effective parameter search space and increases the parameter estimation complexity for an eavesdropper \cite{bb CP-AFDM}, \cite{bb AFDM_secure_channel}.

Beyond AFDM-specific chirp parameter randomization, the proposed fine-grained mechanism incorporates mixed numerology configuration to provide a generalized security enhancement mechanism for multiple 6G candidate waveforms.
In conventional communication systems, static parameter configuration results in highly regular waveform signatures, making waveform vulnerable to identification and exploitation by unauthorized receivers. 
In contrast, the dynamic adaptation of mixed numerology parameters, including subcarrier spacing, CP patterns and lengths, bandwidth, and modulation and coding schemes (MCS), transforms fixed configurations into varying waveform characteristics, thereby increasing signal uncertainty and enhancing endogenous security.

For instance, CP design is employed to enhance anti-interception capabilities. While CP techniques mitigate multipath delay spread, its inherent periodic structure can be exploited for signal interception and synchronization by adversary. By changing CP patterns or lengths, the mechanism disrupts the statistical regularity of signal to prevent potential interception or spoofing attacks. 
Besides, the scaling of subcarrier spacing is utilized to counter malicious eavesdropping in dense 6G scenarios. By intentionally compressing the subcarrier spacing, the system induces controlled ICI.
Legitimate users can effectively compensate for this interference since they possess the synchronized subcarrier compression factor. In contrast, adversaries suffer severe ICI, resulting in degraded signal demodulation performance.
Furthermore, the MCS adjustment provides a robust defense by dynamically adapting to the evolving communication environment. By sensing the real-time channel state information (CSI), the system selects the constellation mapping and error-correction coding schemes most suited to current link conditions. 

In summary, the proposed fine-grained parameter agility mechanism integrates AFDM-specific chirp parameter randomization with generalized mixed numerology reconfiguration. 
This collaborative design provides a universal waveform-level security enhancement strategy for diverse 6G candidate waveforms.

\subsection{Full-Grained Intelligent Agility}
To construct an adaptive physical layer defense for heterogeneous 6G networks, we envision an AI-driven full-grained intelligent agility framework, as illustrated in Fig. \ref{fig:fundamental}. 
This framework would use an AI agent to jointly coordinate coarse-grained waveform agility and fine-grained parameter agility. The discussion below is conceptual and prospective, with detailed algorithm design and simulations left for future work.

Within this full-grained intelligent agility framework, the AI agent  takes environmental situational awareness information, including the channel conditions and security state, as input.
Its reward function jointly considers communication reliability and security performance, enabling the agent to balance transmission robustness with security objectives.
Based on the observed state, the agent outputs the corresponding agility strategy and parameter configuration, including coarse-grained waveform selection and fine-grained parameter adaptation.

Specifically, at the coarse-grained level, the AI agent evaluates the scenario type to select the most resilient waveform candidate, such as transitioning from traditional OFDM to the more Doppler-robust AFDM. Simultaneously, at the fine-grained level, the engine performs adjustments on waveform parameters. This includes the randomized hopping of chirp parameters ($c_1, c_2$) and the general mixed numerology configuration, such as the subcarrier spacing scaling, the CP patterns design, and MCS.
To avoid an excessively large reinforcement learning action space, $c_1$ and $c_2$ are not selected from continuous intervals.
Instead, a finite chirp parameter codebook is constructed in advance within the admissible regions defined in Section \ref{sec3.2}, and the agent selects the corresponding codeword index.
Consequently, by jointly coordinating coarse-grained waveform selection and fine-grained parameter adaptation, the envisioned AI-driven full-grained intelligent agility could support an adaptive trade-off between communication reliability and security performance in heterogeneous 6G networks.

\section{Signal Processing Strategies for AFDM against IEJS}
In this section, we introduce several signal processing strategies based on the proposed fine-grained parameter agility mechanism, emphasizing its security performance and implementation feasibility. 

\begin{figure*}[t!]
    \centering
    \includegraphics[width=1\linewidth]{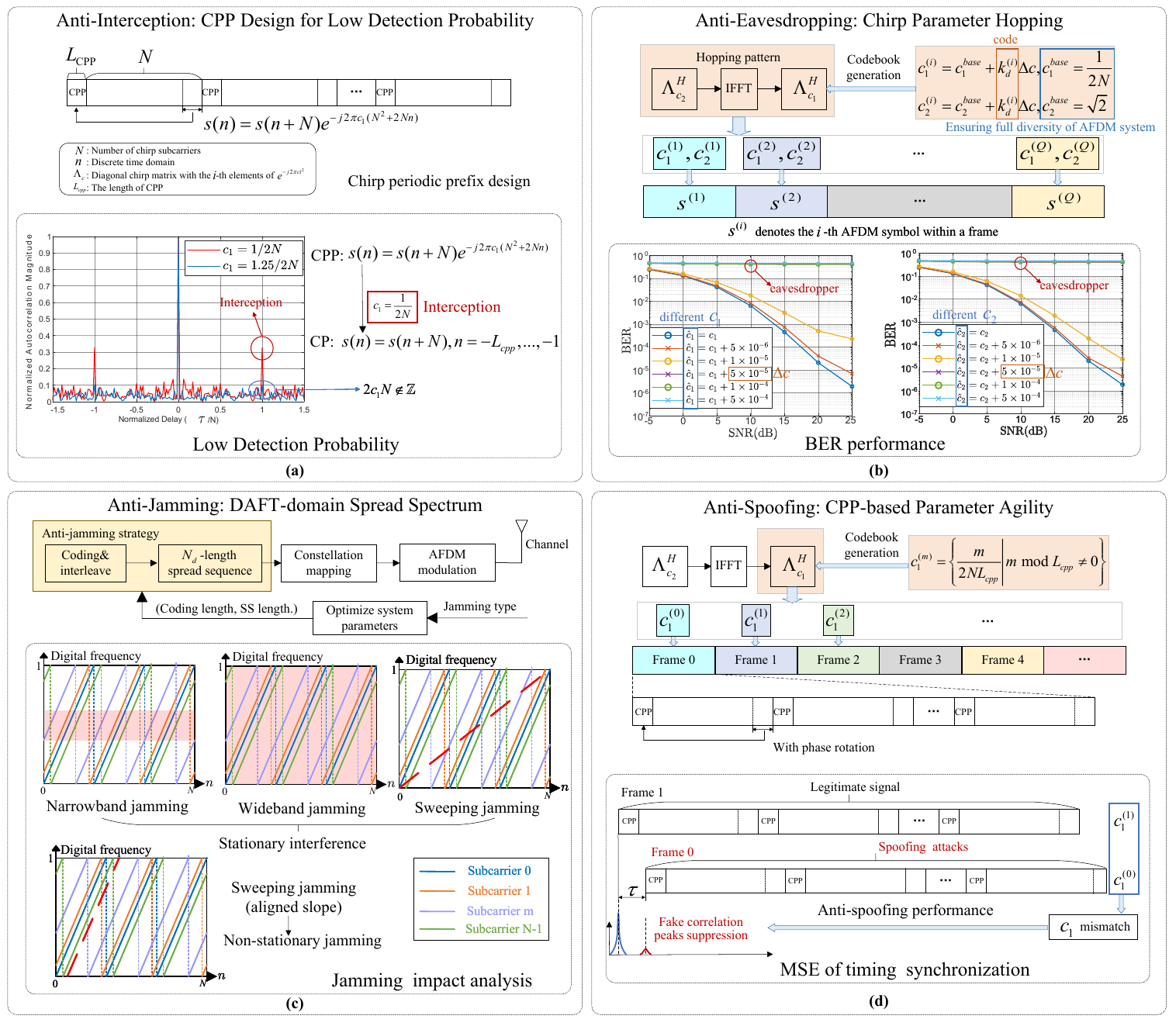}
    \caption{Multidimensional security enhancement via AFDM signal processing strategies: a) Secure CPP design for anti-interception; b) Dynamic chirp parameter hopping for anti-eavesdropping; c) DAFT-domain spread spectrum and parameter optimization for anti-jamming. d) CPP-based parameter agility design for anti-spoofing}
    \label{fig:signal process}
\end{figure*}

\subsection{CPP Design for Anti-Interception}
Precise synchronization is essential for maintaining waveform orthogonality and reliable demodulation. 
However, conventional synchronization schemes rely heavily on repetitive CP structures. 
When adversary perform blind autocorrelation, the repeated CP components generate prominent correlation peaks, which reveal symbol boundaries and timing offsets. Such predictable synchronization signatures increase the risk of signal interception.
To address this challenge, an effective solution is an AFDM-based parameter agility scheme utilizing a chirp-periodic prefix (CPP) embedded with a $c_1$-dependent phase rotation function.
As illustrated in Fig. \ref{fig:signal process}(a), the correlation characteristics of the AFDM-based CPP are closely related to the chirp parameter $c_1$. By carefully selecting $c_1$, the coherent accumulation of correlation peaks can be significantly suppressed. For legitimate receivers, the synchronized $c_1$ enables the corresponding phase compensation, allowing the correlation peak to be accurately reconstructed for reliable symbol timing acquisition. 
In contrast, unauthorized receivers without knowledge of the phase rotation observe a noise-like autocorrelation response, where the synchronization signature is suppressed and the difficulty of signal interception is increased.

\subsection{Chirp Parameter Hopping for Anti-Eavesdropping}
The blind demodulation capability of an eavesdropper is fundamentally limited by the search complexity over the signal parameter space. Conventional fixed-parameter waveforms are susceptible to eavesdropping and signal feature analysis due to their inherent predictability. 
To enhance physical layer security, an effective way is an AFDM-based fine-grained agility scheme utilizing chirp parameter hopping \cite{bb AFDM_chirp hopping}. In this approach, the legitimate communication parties predefine hopping parameter sets for the chirp parameters $c_1$ and $c_2$. To ensure a high degree of security, the hopping parameter sets are not selected arbitrarily; instead, they are rigorously constructed based on the derived parametric mismatch intervals $\Delta c$. As illustrated in Fig. \ref{fig:signal process}(b), when the discrepancy between the adversary's estimated parameters and the actual values exceeds this mismatch interval, it triggers a catastrophic demodulation performance degradation. 
By performing random hopping of $c_1$ and $c_2$ across symbols within a frame under the prescribed parameter sets, the system effectively enlarges the eavesdropper's search space and enhances physical layer security.
The legitimate transceivers only need to synchronize the index of the selected chirp parameter pair $(c_1,c_2)$ through a predefined parameter codebook, while the corresponding transform configuration can be locally obtained at the receiver.
Fig. \ref{fig:simulation}(a) illustrates the Cramér-Rao lower bound (CRLB) for the estimation of chirp parameters.
It provides a theoretical lower bound on the root mean square error (RMSE) between the estimated and true parameters of eavesdroppers with perfect CSI.
The plotted bounds, lower than the mismatch interval $\Delta c$, indicate that Eve may recover information.
However, these bounds are obtained under idealized assumptions favorable to Eve.
In practice, imperfect CSI and parameter agility make it harder for Eve to maintain the accuracy needed to avoid severe demodulation degradation.

\subsection{DAFT-Domain Spread Spectrum for Anti-Jamming}
To enhance resilience against high-power jamming, the proposed scheme incorporates an adaptive DAFT-domain spread spectrum (SS) mechanism as a key dimension of parameter agility, as illustrated in Fig. \ref{fig:signal process}(c). 
By employing the affine Fourier transform (AFT) convolution theorem and the stationary phase principle, interference in the DAFT domain is analytically characterized into stationary and non-stationary types. 
Stationary interference, including TJ, NBJ, BBJ, and SWJ (with a slope misaligned to the AFDM subcarriers), exerts an identical impact across all subcarriers. In contrast, non-stationary interference occurs when the SWJ slope aligns with the AFDM subcarriers, resulting in localized energy concentration.
Based on the analytical relationship between interference impacts and the spreading sequence length $N_d$, this scheme optimizes $N_d$ to  balance the effectiveness of interference spreading and resource utilization efficiency.
Fig. \ref{fig:simulation}(b) and Fig. \ref{fig:simulation}(c) provide the packet throughput of the proposed AFDM system with adaptive parameter optimization under non-stationary and stationary jamming, respectively.
Consequently, the adaptation of $N_d$ mitigates the stationary and non-stationary interferences, ensuring robust and efficient transmission \cite{bb AFDM_jamming}.

\subsection{CPP-based Parameter Agility for Anti-Spoofing}
\begin{figure}[htbp]
     \centering
     \includegraphics[width=0.73\linewidth]{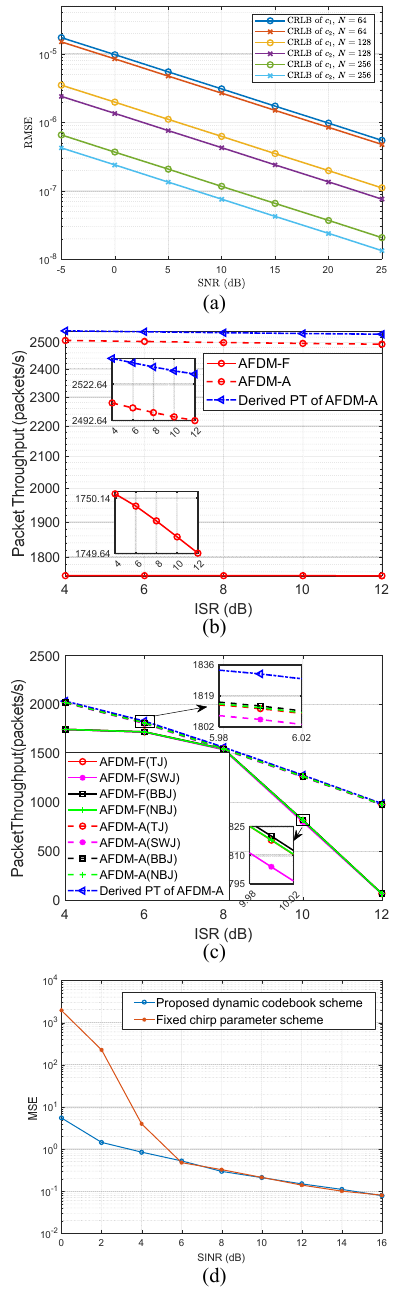}
     \caption{Security performance of signal processing strategies based on AFDM agility mechanism: a) CRLB for the eavesdropper’s estimation of $c_1$ and $c_2$; b) Packet throughput versus ISR under non-stationary jamming impact;
     c) Packet throughput versus ISR under stationary jamming impact.
     (AFDM-F refers to fixed parameter AFDM system; AFDM-A refers to adaptive parameter AFDM system; PT refers to packet throughput. 
     The packet throughput is evaluated under a $15$ MHz bandwidth with $N=992$ subcarriers.)
     d) MSE of synchronization time estimation versus SINR under spoofing attack}
     \label{fig:simulation}
 \end{figure}

As illustrated in Fig. \ref{fig:signal process}(d), by replaying previously intercepted legitimate signals, adversaries can generate false correlation peaks at the legitimate receiver, misleading timing synchronization. 
Such vulnerability mainly originates from the static nature of conventional synchronization signatures.
To address this challenge, we introduce a CPP-based parameter agility scheme. 
The chirp parameter $c_1$ varies across frames, making the phase compensation required for correlation frame-dependent.
Consequently, the legitimate receiver can accurately reconstruct the correlation peak via matched phase compensation, whereas any replayed signal from a previous frame experiences a phase mismatch due to the inconsistent $c_1$, thereby preventing successful spoofing. 
Fig. \ref{fig:simulation}(d) shows the mean squared error (MSE) of timing synchronization versus SINR under spoofing attack. Compared to the conventional fixed parameter AFDM, the dynamic codebook scheme of $c_1$ maintains robust synchronization performance even under spoofing attacks.

\section{Application Scenarios for AFDM against IEJS}
In this section, we discuss several application scenarios of the proposed AFDM-based security agility mechanism.

\subsection{Non-Terrestrial Network}
Non-terrestrial network (NTN) integrates satellites, high-altitude platform stations, and unmanned aircraft systems, providing broader coverage, higher capacity, and more flexible connectivity compared with conventional terrestrial networks. 
However, the wide coverage of NTN makes transmitted signals more accessible to unauthorized receivers, facilitating signal interception and subsequent targeted jamming.
Meanwhile, the extensive interconnection of heterogeneous space and aerial platforms expands the attack surface.
AFDM holds great potential for NTN due to its superior Doppler resilience capabilities.
The proposed agile AFDM security mechanism further exploits fine-grained chirp parameter randomization to accommodate diverse channel conditions and security requirements across heterogeneous platforms, thereby providing  flexible waveform-level security enhancement  for future NTN systems.

\subsection{Low-altitude Wireless Network}
Low-altitude wireless network (LAWN) integrates aerial and terrestrial nodes into a three-dimensional framework for communication, sensing, and control. 
LAWN is characterized by densely cluttered nodes and rapidly evolving topologies. Although these features enhance connectivity efficiency, they inherently increase susceptibility to signal interception, global positioning system (GPS) spoofing, and malicious jamming.
AFDM proves to be a powerful enabler for LAWN due to its ability to achieve full diversity gains and its inherent precise sensing capabilities. 
The proposed agility mechanism enhances waveform-level security by dynamically varying waveform parameters, thereby increasing the difficulty of waveform identification and signal reconstruction for unauthorized receivers. 

\subsection{Vehicular Network}
Vehicular network integrates diverse communication entities, including vehicles, infrastructure and sensors to facilitate intelligent services. 
However, this large-scale technological integration comes with severe security challenges. Specifically, the open and dynamic nature of vehicular network makes communication links highly susceptible to eavesdropping attacks. The reliance on location-based services allows adversaries to easily deceive the network with false position data. 
To address these challenges, the proposed AFDM-based agility mechanism provides a robust physical layer solution, ensuring reliable and secure coordination in high-mobility vehicular network.

\subsection{Underwater Acoustic Network}
Underwater acoustic network (UWAN) operates in hostile and unattended environments with channel characterized by limited capacity, large delay spread, and rapid time variations. These resource constraints render traditional complexity-based encryption impractical, leaving the physical layer vulnerable to eavesdropping attack. Furthermore, UWAN is susceptible to energy-efficient reactive jamming, where adversaries inject interference upon detecting transmission activity. 
AFDM exhibits exceptional adaptability to the complex characteristics of UWAN channels. 
The proposed agility mechanism further achieves endogenous security at the waveform level without complex encryption, thereby ensuring  reliable signal transmission even in the most challenging and resource-constrained environments.

\subsection{Integrated Sensing, Navigation,  Communication, Computing and Control}
The evolution of SAGSIN drives a transformative shift from isolated functionalities toward security-enhanced integrated sensing, navigation, communication, computing and control (ISN3C). ISN3C is characterized by the deep coupling of multidimensional resources, enabling seamless service coordination and maximized efficiency across heterogeneous platforms. 
However, this high level of integration significantly expands the attack surface, a single attack in the sensing or navigation plane can propagate into the entire functional plane, resulting in severe cascading failures. 
To secure this integrated architecture, the proposed AFDM-based full-grained agility mechanism serves as a critical physical layer enabler. By autonomously customizing waveform signatures, the system satisfies the diverse requirements of the ISN3C framework, such as reliable communication, precise sensing, and resilient navigation. This flexibility effectively ensures the end-to-end integrity of the entire ISN3C link.

\section{Directions for Future Research}
In this section, we outline several prospective research directions to further extend the capabilities of the proposed AFDM agility mechanism.

\subsection{Universal Paradigm for Waveform-Level Endogenous Security}
A promising research direction is the development of a universal paradigm for waveform-level endogenous security across diverse 6G environments \cite{bb unified waveform}. 
This requires extending security agility to emerging waveform candidates, such as fractional Fourier transform OFDM (FrFT-OFDM) and orthogonal time frequency space (OTFS), by exploiting their specific configurable parameters. 
By introducing waveform-specific parameter agility, the communication waveform can be transformed into an adaptive and self-protecting entity.
Such an evolution is crucial for supporting the heterogeneous and massive connectivity of future SAGSIN architectures under increasingly sophisticated and hybrid security threats.

\subsection{Integration of Agility Mechanism and Conventional Security Strategies}
To establish a more robust security foundation, future research should explore the deep integration of waveform agility with established security protocols, such as artificial noise (AN) generation and directional beamforming.
For example, waveform agility can be jointly optimized with AN generation by adapting the AN distribution according to different waveform configurations, thereby improving interference efficiency against eavesdroppers while maintaining legitimate-link reliability.
This integration facilitates the joint scheduling of multidimensional resources across the time, frequency, and spatial domains, thereby constructing a unified multi-domain collaborative secure communication architecture that enhances resilience against sophisticated and hybrid attacks.

\subsection{Dual Endogenous Security for ISAC Paradigm}
Integrated sensing and communications (ISAC) is a cornerstone of 6G but introduces dual threats to data security and sensing privacy. AFDM, characterized by its chirp-based subcarriers, is recognized as a highly promising waveform for ISAC due to its superior sensing capabilities. While existing research has explored AFDM-based agility mechanism for communication security, investigations into the sensing dimension remain relatively limited. Therefore, future research should be dedicated to extending the proposed AFDM-based agility mechanism to the ISAC paradigm, ultimately achieving dual endogenous security for both communication data and sensing information.

\subsection{Multi-Source Information Driven Intelligent Security}
Building upon the advancement in adaptive modulation and coding schemes (AMC) selection and AI-driven waveform selection \cite{bb waveform decision}, future research can further broaden the scope of agility by integrating cross-layer, multi-source intelligence. 
In this evolving paradigm, an AI decision engine investigates real-time environmental context, specific link requirements, and security constraints to orchestrate a full-grained agility strategy. 
This engine orchestrates a full-grained agility strategy by coupling coarse-grained waveform switching with fine-grained parameter optimization (e.g. $c_1, c_2$ and other waveform parameters). Such real-time adaptation to dynamic environments establishes a robust, endogenous security foundation across heterogeneous 6G networks.

\section{Conclusion}
This article investigates a multidimensional agility mechanism based on the AFDM waveform to simultaneously enhance communication robustness and waveform-level security against hybrid IEJS threats in 6G heterogeneous networks.
By analyzing IEJS threat models, we demonstrate the necessity of evolving from fixed waveform designs toward flexible agility. 
We develop a structured mechanism incorporating coarse-grained waveform agility to accommodate heterogeneous networks and fine-grained parameter agility to introduce dynamic uncertainty against attackers. We further envision a full-grained intelligent agility mechanism leveraging AI to achieve autonomous environment awareness and real-time strategy optimization.
By exploring key signal processing techniques and prospective application scenarios, this work provides a robust architectural foundation and strategic insights for the development of secure and resilient waveforms in next-generation wireless communications.

\section*{Acknowledgments}
The work of Caiqin Li, Haibo Chen, Xingyao Zhang, and Yanqun Tang was supported in part by the National Science and Technology Major Project of Cyberspace Security under Grant No. 2026ZD1502404, in part by the Key Program of the NSAF Joint Fund of the National Natural Science Foundation of China under Grant U2630212, in part by the National Key Laboratory of Electromagnetic Energy under Project No. 614221725020303, and in part by the Shenzhen Science and Technology Major Project under Grant KJZD20240903102000001.
The work of Chunjiang Ma was supported by the National Natural Science Foundation of China under Grant 62531025.
The work of Di Zhang was supported by Natural Science Foundation of China under Grants 62001423 and U22A2001, the Henan Natural Science Foundation for Excellent Young Scholars under Grant 242300421169, the Sun Yat-sen University Talent Initial Funds under Grant 76160-12256017 and Grant 76160-12266015.
The work of Yao Ge was supported by A*STAR under the RIE2025 Industry Alignment Fund-Industry Collaboration Projects (IAF-ICP) Funding Initiative (Award: I2501E0045), as well as cash and in-kind contribution from the industry partner(s).
The work of Yuanhan Ni was supported in part by the National Natural Science Foundation of China under Grant 62601035.
The work of Kaizhi Huang was supported by the National Natural Science Foundation of China under Grant 62601884.

\section*{Biographies}
\small{
\noindent \textbf{Caiqin Li} (licq6@mail2.sysu.edu.cn) received her B.Eng. degree from Northeastern University, China, in 2026. She is currently pursuing the D.Eng. degree with the School of Electronics and Communication Engineering, Sun Yat-sen University, China. Her research interests include advanced waveform design, physical layer security, and endogenous security for next-generation wireless communications.\\

\noindent \textbf{Haibo Chen} (chenhb79@mail2.sysu.edu.cn) received M.Eng. degree in electronic and communication engineering from Sun Yat-sen University, China, in 2026. His research interests include secure waveform design and physical layer security for next-generation wireless communications.\\

\noindent \textbf{Xingyao Zhang} (zhangxy956@mail2.sysu.edu.cn)  received the B.S. degree in electronic information science and technology from the
School of Electronic Information, Central South University, Changsha, China, in 2024. She is currently pursuing the M.Eng. degree in information
and communication engineering with the School of Electronics and Communication Engineering, Sun Yat-sen University, Shenzhen, China. Her research interests include advanced waveform design frameworks, multi-carrier modulation systems, and Integrated Sensing and Communications (ISAC) for next-generation wireless communications. She was a recipient of the National Scholarship of China.\\

\noindent \textbf{Haoran Yin} (Member, IEEE) (yinhr@gbu.edu.cn) received his B.Eng. and Ph.D. (Hons.) degrees from the School of Electronics and Communication Engineering, Sun Yat-sen University, Shenzhen, China, in 2021 and 2026, respectively. From 2025 to 2026, he was a visiting researcher at the Wireless Research Lab, New York University (NYU) Abu Dhabi, Abu Dhabi, United Arab Emirates. He is currently an Assistant Professor with the School of Computing and Information Technology, Great Bay University, Dongguan, China. He was a recipient of the IEEE PIMRC 2025 Best Paper Award and served as a workshop TPC Co-Chair in IEEE WCNC 2027. His research interests include advanced waveform design for Affine Frequency Division Multiplexing (AFDM) and Integrated Sensing and Communications (ISAC) for next-generation wireless communication networks.\\

\noindent \textbf{Yanqun Tang} (Member, IEEE) (tangyq8@mail.sysu.edu.cn) received the B.Sc., M.Sc., and Ph.D. degrees from the School of Electronic Science and Engineering, National University of Defense Technology, Changsha, China, in 2007, 2009, and 2013, respectively. He is currently an Associate Professor with the School of Electronics and Communication Engineering, Sun Yat-sen University, Shenzhen, China. His research interests are integrated sensing and communication, full duplex communications, wireless physical-layer security, and machine learning techniques for wireless communications. He was a recipient of the IEEE PIMRC 2025 Best Paper Award and served as the Technical Program Co-Chair for the AFDM Workshops in IEEE/CIC ICCC 2025.
\\

\noindent \textbf{Chunjiang Ma} (machunjiang13@nudt.edu.cn) received his Ph.D. degree from the National University of Defense Technology, Changsha, China. He is currently with the College of Electronic Science, National University of Defense Technology, Changsha, China. His research interests include satellite navigation, wireless positioning, advanced waveform design, GNSS signal processing, and anti-jamming and anti-spoofing techniques for satellite navigation systems.
\\

\noindent \textbf{Di Zhang} (Senior Member, IEEE) (dr.di.zhang@ieee.org) is currently an Associate Professor at Sun Yat-sen University, Shenzhen, China. His research interests include wireless communications and networking, especially the short packet communications and its applications. He received the Pengcheng Distinguished Professor of Shenzhen City in 2026, the Excellent Young Scholar Grant from Henan Natural Science Foundation in 2024,  the Second Prize Award for Natural Science of Henan Province in 2025, the Second Prize Award for Science and Technology Progress of Henan Province in 2024, the First Prize Award for Science and Technology Progress of Henan Province in 2022 and the ITU Young Author Recognition in 2019.
\\

\noindent \textbf{Yao Ge} (Senior Member, IEEE) (yao.ge@ntu.edu.sg) received the Ph.D. degree in Electronic Engineering from The Chinese University of Hong Kong (CUHK), Shatin, Hong Kong, in 2021, and the M.Eng. degree (research) in Communication and Information System and the B.Eng. degree in Electronics and Information Engineering from Northwestern Polytechnical University (NPU), Xi'an,
China, in 2016 and 2013, respectively. He is currently a Research Fellow with the AUMOVIO-NTU Corporate Lab, Nanyang Technological University (NTU), Singapore. His current research interests include wireless communications and signal processing, Integrated Sensing and Communications (ISAC), low-altitude and satellite communications, estimation, localization and detection, MIMO and multi-carrier transmissions, multiple access and wireless network security, optimization, statistical signal processing, and AI-enabled wireless signal processing.\\

\noindent \textbf{Yuanhan Ni} (Member, IEEE) (yuanhanni@buaa.edu.cn) received his B.E. and Ph.D. degrees in electrical engineering from Beihang University, China, in 2017 and 2023, respectively. His research interests include Integrated Sensing and Communications (ISAC), physical layer security, and Affine Frequency Division Multiplexing (AFDM) waveform.
\\

\noindent \textbf{Kaizhi Huang} (huangkaizhi@tsinghua.org.cn) received her Ph.D. degree from Tsinghua University, Beijing, China, in 2003. She is currently a Professor at the China National Digital Switching System Engineering and Technological Research Center (NDSC), Zhengzhou, China. Her research interests include wireless communications, wireless network security, physical layer security, signal processing, and Integrated Sensing and Communications (ISAC). She won one National Science and Technology Progress and Innovation Team Award. She has published over 150 academic papers, including more than 60 SCI-indexed and more than 70 EI-indexed. And she was selected as one of the Top 1\% Highly Cited Scholars in China in 2026 by CNKI.
\\

\vfill
\end{document}